\documentclass{article}
\usepackage{graphicx}
\usepackage{pifont}
\usepackage{geometry}
\usepackage[cmex10]{amsmath}
\usepackage{array}
\usepackage{multirow}
\usepackage{bm}
\usepackage{mdwmath}
\usepackage{xcolor,soul,framed}
\usepackage{cite}
\usepackage{eqparbox}
\usepackage{url}
\usepackage{amsmath}
\usepackage{multirow}
\usepackage{amssymb}
\usepackage{textcomp}
\usepackage{bm}
\usepackage{dblfloatfix}
\usepackage{anyfontsize}

\usepackage{cite}
\usepackage{amsmath,amssymb}
\usepackage{booktabs}
\usepackage{url}
\usepackage{array}
\usepackage{subcaption}
\usepackage{adjustbox}
\usepackage{float}
\usepackage{soul}
\usepackage{xcolor}
\usepackage{graphicx}
\usepackage{tikz}
\usetikzlibrary{arrows.meta}
\usepackage[siunitx,RPvoltages]{circuitikz}
\definecolor{tcMeter}{HTML}{00629B}
\tikzset{
  tc/base/.style={line width=0.5pt, font=\footnotesize,
                  line cap=round, line join=round},
  tc/lab/.style={inner sep=1pt, align=center},
  tc/meas/.style={inner sep=0.8pt, align=center, font=\scriptsize, text=tcMeter},
  pics/trafo/.style={code={
    \draw (-2.6pt,0) circle (4.6pt);
    \draw ( 2.6pt,0) circle (4.6pt);
    \coordinate (-w) at (-7.2pt,0);
    \coordinate (-e) at ( 7.2pt,0);
  }},
  pics/meter/.style={code={
    \draw[fill=white, rounded corners=1pt] (-3.6pt,-4.6pt) rectangle (3.6pt,4.6pt);
    \fill[tcMeter!25] (-2.4pt,0.9pt) rectangle (2.4pt,3.3pt);
    \draw[line width=0.3pt] (-2.4pt,0.9pt) rectangle (2.4pt,3.3pt);
    \fill[tcMeter] (-1.6pt,-2.2pt) circle (0.55pt) (0,-2.2pt) circle (0.55pt)
                   (1.6pt,-2.2pt) circle (0.55pt);
    \coordinate (-n) at (0, 4.6pt);
    \coordinate (-s) at (0,-4.6pt);
    \coordinate (-w) at (-3.6pt,0);
    \coordinate (-e) at ( 3.6pt,0);
  }},
  pics/house/.style={code={
    \draw[fill=white] (-3.4pt,0) -- (3.4pt,0) -- (3.4pt,5pt) -- (0,8.4pt)
                      -- (-3.4pt,5pt) -- cycle;
  }},
}

\definecolor{darkgreen}{RGB}{0,102,51}

\newgeometry{hmargin={20mm,20mm}}   %
\begin{document}

\title{Scalable Transformer Tap Estimation for Realistic MV/LV Distribution Networks}

\author{Senne Stieners\textsuperscript{1,2}, Mohamed Numair\textsuperscript{1,2}, and Marta Vanin\textsuperscript{1,2}\\
\small \textsuperscript{1}Department of Electrical Engineering (ESAT), Research Group ELECTA Ghent, KU Leuven, Ghent, Belgium\\
\small \textsuperscript{2}EnergyVille, Thor Park 8310, 3600 Genk, Belgium}
\date{}

\maketitle

\begin{abstract}
Transformer tap positions are critical parameters in medium-voltage/low-voltage distribution system analysis, yet the positions recorded in utility databases are often missing, outdated, or incorrect. This degrades the accuracy of distribution system state estimation and weakens the reliability of downstream monitoring and control applications. This paper proposes a scalable tap estimation method for realistic unbalanced distribution networks based on state vector augmentation: the transformer taps are added as continuous variables to a single state estimation problem and estimated together with the network state. A discrete variant is also formulated, and both are compared with brute-force and greedy search methods on a realistic Australian distribution network with 30 transformers, under multiple measurement conditions. The continuous method achieves high tap estimation accuracy when customer-level smart meter measurements are available, with substantially lower computational effort and robustness to noise. The discrete variant, particularly when warm-started with the continuous solution, achieves the highest accuracy in most scenarios at a considerably higher computational cost. Correcting the tap positions substantially reduces voltage magnitude estimation errors and improves the reliability of voltage limit violation detection. This allows utilities to assess whether their present measurement infrastructure is sufficient to identify the tap positions.
\end{abstract}


\section{Introduction}
\subsection{Background and Motivation}
As distribution networks are pushed closer to their
operational limits~\cite{Schmaranz2021}, due to increasing
integration of distributed energy resources and the electrification of
heating, transport, and industry~\cite{IEA2025}, distribution system operators (DSOs) move toward
more active, data-driven operation. Active network management (ANM)
combines monitoring, control, and planning methods to coordinate
flexible resources and controllable network assets, maintain voltages
and loading within limits, and defer costly
network reinforcement~\cite{EDSO2022}.

Distribution system state estimation (DSSE) is a key enabler of ANM~\cite{Vanin2022}. By combining available measurements with a physical network model, DSSE reconstructs the most likely operating state of the network~\cite{Primadianto2017,Vanin2022}. It thereby provides the foundation for monitoring, bad data screening, and model validation, while supplying the necessary input for ANM functions such as voltage control and congestion management.

However, the quality of the state estimate is fundamentally limited by the quality of the underlying network model. In real distribution networks, network databases often contain erroneous or incomplete information on connectivity, impedance data, and transformers~\cite{Geth2023}.

Among these sources of uncertainty are transformer tap positions: these settings are not always systematically registered in distribution network databases, and manual adjustments during field interventions may remain unreported. For example, Hosseini et al.~\cite{Hosseini2025} report that nearly half of the recorded tap positions in a real distribution network were incorrect.

As a result, the tap position assumed in the digital network models that DSOs use for calculations can differ from the actual tap position of the physical transformers. This creates a systematic bias between the actual and calculated voltages, which increases measurement residuals and reduces DSSE accuracy and trustworthiness~\cite{Deakin2024,Hosseini2025}.
Deakin et al.~\cite{Deakin2024} show that updating the tap information in the digital twin model of a distribution network reduces these residuals and improves model-measurement consistency, but do not propose a method to solve this data quality issue.

Since manual verification of tap positions is impractical at scale and
difficult to maintain over time, automated tap estimation from available
measurements is becoming increasingly relevant for reliable medium-voltage/low-voltage (MV/LV) network
calculations and operation. This can be formulated as a parameter
estimation (PE) problem within DSSE~\cite{Abur2004}.

\subsection{Related Work}
\label{sec:related_work}

Conventional state estimation (SE) reconstructs the most likely electrical state from redundant noisy measurements~\cite{Schweppe1970}, whereas PE targets uncertain model quantities, such as line parameters and tap ratios, whose incorrect values can create systematic model-measurement mismatches~\cite{Abur2004}.

Abur and Gómez-Expósito~\cite{Abur2004} distinguish two classes of PE methods: \emph{1. Residual sensitivity based methods} infer parameter errors from post-estimation residuals and typically require repeated SE runs, whereas \emph{2. State vector augmentation methods} include uncertain parameters directly in the estimation vector, enabling joint SE and PE in a single problem.

The following subsections review the literature on transformer tap estimation, distinguishing between transmission and distribution system applications and highlighting their modeling assumptions, measurement requirements, and scalability limitations.
\subsubsection{\textbf{Transmission System Literature}}
A substantial part of the transmission system literature applies state vector augmentation (SVA) to transformer tap estimation~\cite{Korres2003,Shiroie2008,Pires2014,Lin2017,Mojumdar2021}. Early studies focused on observability analysis and showed that transformer tap estimation requires dedicated phasor measurement unit (PMU) placement, or fictitious-bus formulations~\cite{Korres2003,Shiroie2008}. Later work improves robustness by embedding tap estimation in equality-constrained SE~\cite{Pires2014}, and in a sparse extended least-absolute-value estimator, which uses an \(\ell_1\)-norm formulation for gross-error robustness but remains sensitive to poor initialization~\cite{Lin2017}. Multi-snapshot formulations further improve the accuracy and identifiability of time-invariant transformer-related parameters by combining measurements from multiple time instances~\cite{Mojumdar2021}.

In contrast, other approaches focus on PE without embedding the problem
in an SE framework and therefore do not jointly estimate the electrical
state. These methods infer transformer parameters or tap positions from synchronized or local phasor measurements~\cite{Pegoraro2022,AravindNaidu2021}.

Transmission system methods can perform well thanks to high
measurement redundancy, but their assumptions generally do not hold for
realistic MV/LV networks, characterized by sparse sensing and unbalanced three-phase operation.

\subsubsection{\textbf{Distribution System Literature}}
In distribution systems, SE and PE are particularly challenging due to sparse measurement coverage~\cite{Primadianto2017}. Moreover, the literature on MV/LV transformer tap estimation remains comparatively limited and often relies on assumptions that are not representative of realistic MV/LV networks.

SVA has been proposed for distribution transformer tap estimation, but these approaches rely on relatively measurement-rich environments and balanced-network simplifications. For example, Romero-Ramos et al.~\cite{RomeroRamos2016} show that reliable tap estimation strongly depends on the measurement set available at the secondary side of MV/LV transformers, with configurations including active power, voltage magnitude, and current measurements providing the most informative case, while Ruiz-Garc\'ia et al.~\cite{RuizGarcia2008} treat tap changers within DSSE using comparatively extensive measurements at both transformer terminals and improve robustness through an iteratively reweighted Huber estimator and pseudomeasurements.

Other approaches estimate tap positions separately from state estimation
using data-driven methods. For example, Yusuf et al.~\cite{Yusuf2022} use
voltage-based similarity metrics to reconstruct historical tap positions
and identify regulator types with minimal system knowledge. However, the
method exploits voltage-difference patterns from automatic, voltage-responsive
on-load tap changing, and therefore targets line regulators and substation
load tap changers rather than the off-load MV/LV distribution transformers
considered in this work.

To address the discrete nature of tap positions, combinatorial and search-based methods have been explored. Nanchian et al.~\cite{Nanchian2017} use ordinal optimization,
combining sensitivity-based screening with repeated weighted-least-squares
(WLS)-based DSSE evaluations of a reduced set of candidate tap
configurations. This
reduces the search space compared with exhaustive enumeration, but
still requires multiple DSSE evaluations.

Most recently, Hosseini et al.~\cite{Hosseini2025} formulate transformer
tap estimation as a residual minimization problem using repeated DSSE
evaluations and validate the approach on real DSO data, although the
estimation model assumes
balanced operation. To avoid exhaustive enumeration of all tap
combinations, they propose two search strategies: a greedy algorithm
that iteratively selects tap changes that reduce the SE residuals, and
a Hybrid Deep Generative model that explores the tap configuration
space more globally and quantifies uncertainty. However, both
approaches avoid exhaustive enumeration, remain search-based and
require repeated DSSE evaluations, which can become computationally
demanding as the number of transformers increases. Greedy search is additionally sensitive to local optima.

Overall, existing tap estimation approaches either rely on impractical measurement conditions, simplified (balanced) model assumptions, or scale poorly when multiple transformers are considered.

\subsection{Scope of the Paper and Contributions}
\label{subsec:scope_contributions}

This paper develops a novel, scalable method for
transformer tap ratio estimation based on SVA for realistic unbalanced
distribution networks. The tap ratios are estimated jointly with the network's bus voltages in both a continuous and a discrete variant, recovering the tap ratios of all transformers within a single DSSE solve rather than
through repeated DSSE operations or combinatorial searches.

The method is developed to help DSOs verify and correct the tap
positions recorded in their database, accounting for their available
measurement infrastructure and network scale.
Beyond improving database accuracy, correctly knowing the tap position
also lets a DSO recognize when a local voltage issue could be resolved
by adjusting the transformer tap itself, avoiding unnecessary and more
costly interventions such as network reinforcement. Since MV/LV tap
changers are typically off-load and thus
time-invariant~\cite{RomeroRamos2016}, the proposed tap estimation can
act as a one-off calibration step, allowing DSOs to update their
network database once and rely on it for subsequent DSSE and ANM functionalities.

Table~\ref{tab:literature_comparison} summarizes the main characteristics of
existing transformer tap estimation approaches and positions the proposed
method with respect to the literature. To the best of
the authors' knowledge, no prior approach combines an unbalanced
distribution network model, realistic measurement conditions, and state
vector augmentation, making the proposed method novel and applicable to real-life networks. As the computational results will show, it is also scalable.

\begin{table}[H]
\centering
\caption{Comparison of Transformer Tap Estimation Literature.}
\label{tab:literature_comparison}
\scriptsize
\setlength{\tabcolsep}{8pt}
\renewcommand{\arraystretch}{1.0}
\resizebox{\textwidth}{!}{%
\begin{tabular}{ccccccc}
\toprule
\textbf{Ref.} &
\textbf{Year} &
\textbf{Network} &
\textbf{Measurement Placement} &
\textbf{Measurement Type} &
\textbf{Tap Estimation} &
\textbf{PE Type}
\\
\midrule
\cite{Korres2003}
& 2003
& Transmission
& Idealistic
& \textbf{Synthetic}
& \textbf{Yes}
& \textbf{State vector augmentation}
\\
\cite{Shiroie2008}
& 2008
& Transmission
& Idealistic
& \textbf{Synthetic}
& \textbf{Yes}
& \textbf{State vector augmentation}
\\
\cite{Pires2014}
& 2014
& Transmission
& Idealistic
& \textbf{Synthetic}
& \textbf{Yes}
& \textbf{State vector augmentation}
\\
\cite{Lin2017}
& 2017
& Transmission
& Not specified
& \textbf{Synthetic}
& \textbf{Yes}
& \textbf{State vector augmentation}
\\
\cite{Mojumdar2021}
& 2021
& Transmission
& Idealistic
& \textbf{Synthetic}
& No
& \textbf{State vector augmentation}
\\
\cite{Pegoraro2022}
& 2022
& Transmission
& Idealistic
& \textbf{Synthetic}
& \textbf{Yes}
& Parameter-only
\\
\cite{AravindNaidu2021}
& 2021
& Transmission
& Idealistic
& \textbf{Synthetic}
& \textbf{Yes}
& Parameter-only
\\
\cite{RomeroRamos2016}
& 2016
& Balanced Distribution
& Semi-realistic
& \textbf{Synthetic}
& Detection
& \textbf{State vector augmentation}
\\
\cite{RuizGarcia2008}
& 2008
& Balanced Distribution
& Not specified
& Not specified
& \textbf{Yes}
& \textbf{State vector augmentation}
\\
\cite{Yusuf2022}
& 2022
& Balanced Distribution
& Idealistic
& Real
& \textbf{Yes}
& Data-driven
\\
\cite{Nanchian2017}
& 2017
& \textbf{Unbalanced Distribution}
& Not specified
& \textbf{Synthetic}
& \textbf{Yes}
& Residual sensitivity
\\
\cite{Hosseini2025}
& 2025
& Balanced Distribution
& \textbf{Realistic}
& Real
& \textbf{Yes}
& Residual sensitivity
\\
\midrule
\textbf{This work}
& \textbf{2026}
& \textbf{Unbalanced Distribution}
& \textbf{Realistic}
& \textbf{Synthetic}
& \textbf{Yes}
& \textbf{State vector augmentation}
\\
\bottomrule
\end{tabular}%
}
\end{table}

The other contributions of this paper are:
\begin{itemize}
    \item an accuracy assessment across realistic measurement
    scenarios and noise levels, showing how tap estimation
    accuracy varies with the available measurement infrastructure;

    \item the only existing thorough comparison of the continuous and discrete SVA variants against literature benchmarks
    such as brute-force search and greedy search; and

    \item a quantification of the operational benefit of tap correction,
    in terms of both voltage estimation accuracy and the ability of DSSE
    to correctly detect voltage limit violations,
    with and without tap estimation.
\end{itemize}

The three items above, together, allow utilities and other researchers to understand what is possible with a given measurement infrastructure, which tap estimation method is accurate and scalable for a given network size, and whether the benefits are worth the effort.

The proposed methods are validated on a realistic Australian MV/LV network with 30 MV/LV transformers and more than 3,000 buses. Both the implementation of the methods and the case studies are made publicly available at \url{https://github.com/SenneStieners/PowerModelsDistributionStateEstimation.jl}.

The remainder of the paper is organized as follows.
Section~\ref{sec:methodology} presents the transformer model
(\ref{subsec:transformer_model}), the proposed state vector augmentation
method (\ref{subsec:augmented_tap}), and the residual-based search methods
(\ref{subsec:residual_benchmarks}). Section~\ref{sec:test_setup} introduces the
dataset and case study settings. Section~\ref{sec:results} discusses the
numerical results. Section~\ref{sec:conclusion} concludes the paper.

\section{Methodology}
\label{sec:methodology}

\subsection{Transformer Model}
\label{subsec:transformer_model}
In this work, the tap position affects the network model only through the
voltage and current ratio between the transformer terminals, so the level of
detail in this model directly affects the tap estimate. LV feeders are inherently unbalanced, since they typically supply
single-phase customers unevenly across phases, and the transformer
model must account for this. The single-phase representation below
first introduces the transformer parameters in an idealized, balanced
setting; the adopted multi-phase representation then extends this to
capture the phase coupling and neutral behavior of practical,
unbalanced MV/LV systems, and is used throughout
this work.

\subsubsection{\textbf{Single-Phase Representation}}

\begin{figure}[H]
    \centering
    \adjustbox{max width=0.7\textwidth}{
\begin{circuitikz}[american, line width=0.5pt, font=\footnotesize,
                   x=1cm, y=1cm, >={Latex[length=3.5pt]}]
  \ctikzset{bipoles/length=0.8cm, resistors/scale=0.85, inductors/scale=0.85}
  \def\H{1.75}\def\r{0.1425}
  \draw (0,\H) to[R, l=$R_1$] (1.05,\H) to[cute inductor, l=$jX_1$] (2.1,\H)
        -- (4.15,\H);
  \draw (2.3,\H) -- (2.3,1.45) -| (2.0,1.3) (2.3,1.45) -| (2.6,1.3);
  \draw (2.0,1.3) to[R, l_=$R_c$] (2.0,0.45) (2.6,1.3) to[cute inductor, l=$jX_m$] (2.6,0.45);
  \draw (2.0,0.45) |- (2.3,0.3) -| (2.6,0.45) (2.3,0.3) -- (2.3,0);
  \draw (4.15,\H) -- (4.15,1.45) \foreach \k in {1,...,4}{ arc(90:-90:\r) } -- (4.15,0);
  \draw (4.85,\H) -- (4.85,1.45) \foreach \k in {1,...,4}{ arc(90:270:\r) } -- (4.85,0);
  \draw (4.43,1.52) -- (4.43,0.23) (4.57,1.52) -- (4.57,0.23);
  \fill (3.97,1.6) circle (0.9pt) (5.03,1.6) circle (0.9pt);
  \node[above, inner sep=2pt] at (4.5,\H) {$N_1\!:\!N_2$};
  \draw (4.85,\H) -- (6.5,\H) to[cute inductor, l=$jX_2$] (7.55,\H)
        to[R, l=$R_2$] (8.6,\H);
  \draw (0,0) -- (4.15,0) (4.85,0) -- (8.6,0);
  \draw[->] (3.2,\H) -- (3.6,\H) node[above, inner sep=2pt] {$I_1$};
  \draw[->] (5.8,\H) -- (5.4,\H) node[above, inner sep=2pt] {$I_2$};
  \foreach \x/\lab/\side in {3.55/V_1/right, 5.25/V_2/right}
    \draw[->] (\x,0.35) -- (\x,1.4) node[midway, \side, inner sep=2pt] {$\lab$};
\end{circuitikz}%
}
    \caption{Single-phase transformer equivalent circuit.}
    \label{fig:placeholder}
\end{figure}
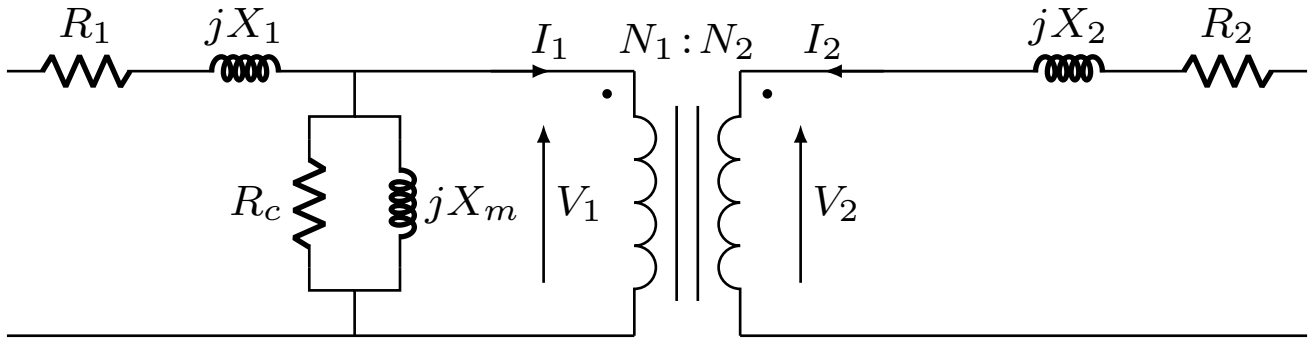

Fig.~\ref{fig:placeholder} illustrates the single-phase transformer equivalent circuit used to introduce the voltage and current transformation and equivalent circuit parameters considered in this work. The primary and secondary windings are linked through an ideal transformer with turns ratio:
\begin{equation}
a = \frac{N_1}{N_2}
    \label{eq:turns_ratio}
\end{equation}
which determines the ideal relationship between the primary and secondary voltage and current magnitudes:
\begin{equation}
    a = \frac{\lvert V_1 \rvert}{\lvert V_2 \rvert} = \frac{\lvert I_2 \rvert}{\lvert I_1 \rvert}.
    \label{eq:tap_relations}
\end{equation}
The series resistances \(R_1\) and \(R_2\) account for copper losses in the primary and secondary windings, while the leakage reactances \(X_1\) and \(X_2\) represent the corresponding leakage flux effects. Together, these series elements determine the load-dependent voltage drop across the transformer. 
The shunt captures the transformer no-load behavior. The core loss resistance \(R_c\) represents iron losses in the magnetic core, mainly due to hysteresis and eddy currents, while the magnetizing reactance \(X_m\) accounts for the magnetizing current needed to establish the main flux. 

\subsubsection{\textbf{Adopted Multi-Phase Representation}}
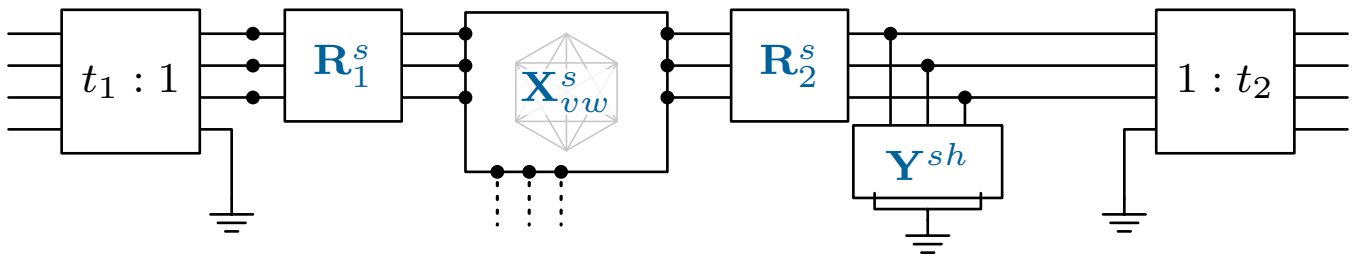
\begin{figure}[H]
    \centering
        \adjustbox{max width=0.7\textwidth}{
\begin{tikzpicture}[tc/base, x=1pt, y=1pt,
    blk/.style={draw, fill=white, line width=0.5pt},
    jn/.style={circle, fill, inner sep=0pt, minimum size=2.6pt}]
  \tikzset{gnd/.pic={\draw (0,0) -- (0,-3) (-4,-3) -- (4,-3) (-2.6,-4.6) -- (2.6,-4.6)
                           (-1.2,-6.2) -- (1.2,-6.2);}}
  \useasboundingbox (0,-33) rectangle (252,14);
  \def\ph{9,3,-3}
  \foreach \y in {9,3,-3,-9}{ \draw (0,\y) -- (10,\y); \draw (242,\y) -- (252,\y); }
  \foreach \y in \ph{ \draw (36,\y) -- (216,\y); }
  \draw (36,-9) -- (42,-9) -- (42,-22); \pic at (42,-22) {gnd};
  \draw (216,-9) -- (210,-9) -- (210,-22); \pic at (210,-22) {gnd};
  \node[blk, minimum width=26pt, minimum height=27pt] at (23,0) {$t_1:1$};
  \node[blk, minimum width=26pt, minimum height=27pt] at (229,0) {$1:t_2$};
  \node[blk, minimum width=22pt, minimum height=21pt] at (63,3)
       {\color{tcMeter}$\mathbf{R}_1^{s}$};
  \node[blk, minimum width=22pt, minimum height=21pt] at (147,3)
       {\color{tcMeter}$\mathbf{R}_2^{s}$};
  \draw[blk] (86,-17) rectangle (124,13);
  \begin{scope}[draw=black!22, line width=0.3pt]
    \foreach \a in {0,...,5}\foreach \b in {0,...,5}{
      \ifnum\a<\b \draw ([shift={(105,-2)}] 60*\a+30:11pt)
                       -- ([shift={(105,-2)}] 60*\b+30:11pt); \fi}
  \end{scope}
  \node[fill=white, fill opacity=0.8, text opacity=1, inner sep=0.5pt] at (105,-2)
       {\color{tcMeter}$\mathbf{X}_{vw}^{s}$};
  \foreach \y in \ph{ \node[jn] at (46,\y) {}; \node[jn] at (86,\y) {};
                      \node[jn] at (124,\y) {}; }
  \foreach \x in {92,98,104}{ \node[jn] at (\x,-17) {};
    \draw[dotted, line width=0.6pt] (\x,-19) -- (\x,-27); }
  \foreach \x/\y in {166/9,173/3,180/-3}{ \node[jn] at (\x,\y) {}; \draw (\x,\y) -- (\x,-8); }
  \node[blk, minimum width=28pt, minimum height=13pt, anchor=north] at (173,-8)
       {\color{tcMeter}$\mathbf{Y}^{sh}$};
  \draw (163,-21) -- (163,-24) -- (183,-24) -- (183,-21) (173,-24) -- (173,-26);
  \pic at (173,-26) {gnd};
\end{tikzpicture}%
}
    \caption{Schematic decomposition of an $n$-winding transformer adapted from \cite{Claeys2020}.}
    \label{fig:claeys_decomposition}
\end{figure}

To represent practical unbalanced MV/LV transformers, this work adopts the
multi-phase decomposition proposed by Claeys et al.~\cite{Claeys2020}, shown
in Fig.~\ref{fig:claeys_decomposition} for the two-winding transformers
considered here. There, an $n$-winding transformer is decomposed into multi-conductor branches, shunts, and ideal lossless two-winding transformers, one per winding. These ideal transformers have voltage ratios $t_1$ and $t_2$ that relate each winding voltage to a common internal voltage level (distinct from the per-unit tap ratio $t$ introduced in Section~\ref{subsec:tap_changer_model}). The branches comprise the winding resistances $\mathbf{R}_1^{s}$ and $\mathbf{R}_2^{s}$ and the short-circuit reactance $\mathbf{X}_{vw}^{s}$, while a shunt admittance $\mathbf{Y}^{sh}$ at winding 2 represents the no-load losses. Since the losses are decoupled per phase, these matrices are
diagonal, while the coupling between phases follows from the winding
connection and vector group. Neglecting the voltage drop across the series
elements, the voltage ratio $a$ of \eqref{eq:tap_relations} follows from the
two ideal transformers as $a = t_1/t_2$. This formulation allows detailed
transformer behavior to be embedded in unbalanced power-flow and SE models
while maintaining computational tractability.

\subsubsection{\textbf{Tap Changer Model}}
\label{subsec:tap_changer_model}
In the considered MV/LV context, tap positions are modeled as discrete
modifications of the effective turns ratio. Consistent with common secondary
substation practice, the tap changer is assumed to act on all three phases
jointly~\cite{Licari2025}. The effective turns ratio is
\begin{equation}
    a = \frac{a_0}{t}
    \label{eq:tap_ratio_definition}
\end{equation}
where \(a_0\) is the nominal turns ratio, as introduced in
\eqref{eq:turns_ratio}, and \(t\) is the per-unit tap ratio. The transformers considered in this work have five discrete tap
positions,
\begin{equation}
    t \in \{0.95,\;0.975,\;1.00,\;1.025,\;1.05\}.
\end{equation}

\subsection{Proposed State Vector Augmentation Method}
\label{subsec:augmented_tap}

\subsubsection{\textbf{Optimization-Based DSSE Formulation}}
\label{subsec:dsse}

The proposed tap estimation method builds on constrained optimization-based DSSE~\cite{Vanin2022}. Unlike~\cite{Vanin2022} and other conventional DSSE formulations, where transformer tap ratios are fixed, the proposed method introduces transformer tap ratios as optimization variables and embeds them in the corresponding transformer constraints. The implementation uses the unbalanced power flow equations provided by PowerModelsDistribution.jl~\cite{Fobes2020}.

The baseline DSSE formulation is first summarized before introducing
the augmented tap variables and their associated constraints. Let \(z \in \mathbb{R}^{m}\) denote the measurement vector, where \(m\) is the number of available measurements, and let \(x \in \mathbb{R}^{n}\) denote the unknown system state vector, where \(n\) is the number of state variables. The measurement error vector is denoted by \(e \in \mathbb{R}^{m}\). The measurement model is
\begin{equation}
    z = h(x) + e,
    \label{eq:measurement_model}
\end{equation}
where \(h(\cdot)\) is the nonlinear measurement function relating the state variables to the measurements.

Instead of solving the conventional WLS
problem directly, the estimator uses a relaxed weighted least-absolute-value
(rWLAV) objective~\cite{Vanin2022}. This choice preserves the residual minimization
interpretation of SE, but replaces squared residuals by
weighted absolute residuals.

For each measurement \(i\), the weighted absolute residual is introduced as
\begin{equation}
    \rho_i =
    \frac{\left|z_i-h_i(x)\right|}{\sigma_i},
    \label{eq:normalized_absolute_residual}
\end{equation}
where \(\sigma_i\) denotes the assumed standard deviation of measurement \(i\). The absolute value in~\eqref{eq:normalized_absolute_residual} is recast as its exact linear relaxation:
\begin{align}
    \rho_i &\geq
    \frac{z_i-h_i(x)}{\sigma_i},
    \label{eq:rwlav_relaxation_pos}\\
    \rho_i &\geq
    -\frac{z_i-h_i(x)}{\sigma_i}.
    \label{eq:rwlav_relaxation_neg}
\end{align}

The rWLAV objective is then obtained by minimizing the sum of the weighted absolute residuals:
\begin{equation}
    \min_{}
    \sum_{i=1}^{m} \rho_i.
    \label{eq:rwlav_objective}
\end{equation}

The (r)WLAV objective is known to limit the effect of large residuals and to
make the estimate less sensitive to bad or outlying measurements relative to
WLS, which is beneficial for joint state and parameter
estimation~\cite{Abur2004}.

The network equations are represented using
current--voltage rectangular formulation with an explicit neutral
conductor (IVREN). In this formulation, the real and imaginary
components of the voltage and current phasors,
including those associated with the neutral conductor, are represented
explicitly. Steady-state network physics are imposed through Kirchhoff's current law (KCL) and Ohm's law.

For each bus \(i\), KCL is enforced separately for the real and imaginary
current components:
\begin{align}
    \sum_{g \in \mathcal{G}_i} I_g^{\mathrm{re}}
    -
    \sum_{d \in \mathcal{L}_i} I_d^{\mathrm{re}}
    &=
    \sum_{(l,i,j) \in \mathcal{E}_i \cup \mathcal{E}_i^{R}}
    I_{lij}^{\mathrm{re}},
    \label{eq:ivr_kcl_re}\\
    \sum_{g \in \mathcal{G}_i} I_g^{\mathrm{im}}
    -
    \sum_{d \in \mathcal{L}_i} I_d^{\mathrm{im}}
    &=
    \sum_{(l,i,j) \in \mathcal{E}_i \cup \mathcal{E}_i^{R}}
    I_{lij}^{\mathrm{im}},
    \label{eq:ivr_kcl_im}
\end{align}
where \(\mathcal{G}_i\) and \(\mathcal{L}_i\) denote the sets of
generators and loads connected to bus \(i\). The sets
\(\mathcal{E}_i\) and \(\mathcal{E}_i^R\) contain the forward and
reverse branch arcs\footnote{The notation for branch arcs and their
indexing convention $(l,i,j)$ follows PowerModelsDistribution.jl~\cite{Fobes2020}.}
incident on bus \(i\). In both sets,
each arc is represented as \((l,i,j)\), such that \(I_{lij}\) denotes
the branch current directed from bus \(i\) toward bus \(j\).

For a branch \(l\) connecting buses \(i\) and \(j\), Ohm's law relates
the voltage drop to the branch current:
\begin{align}
    U_j^{\mathrm{re}}
    &=
    U_i^{\mathrm{re}}
    -
    R_l I_{lij}^{\mathrm{re}}
    +
    X_l I_{lij}^{\mathrm{im}},
    \label{eq:ivr_ohm_re}\\
    U_j^{\mathrm{im}}
    &=
    U_i^{\mathrm{im}}
    -
    R_l I_{lij}^{\mathrm{im}}
    -
    X_l I_{lij}^{\mathrm{re}},
    \label{eq:ivr_ohm_im}
\end{align}
where \(R_l\) and \(X_l\) denote the branch series resistance and reactance
matrices, respectively.

The measurement functions are defined consistently with the IVREN
formulation. Measurements that are not directly represented by the
rectangular voltage and current variables are related to the IVREN
variables through the corresponding measurement equations. In particular,
the voltage magnitude, active power, and reactive power relations are
given by
\begin{align}
    \lvert U\rvert
    &=
    \sqrt{
        \left(U^{\mathrm{re}}\right)^2
        +
        \left(U^{\mathrm{im}}\right)^2
    },
    \label{eq:ivr_voltage_mapping}\\
    P
    &=
    U^{\mathrm{re}} I^{\mathrm{re}}
    +
    U^{\mathrm{im}} I^{\mathrm{im}},
    \label{eq:ivr_active_power_mapping}\\
    Q
    &=
    U^{\mathrm{im}} I^{\mathrm{re}}
    -
    U^{\mathrm{re}} I^{\mathrm{im}}.
    \label{eq:ivr_reactive_power_mapping}
\end{align}

Together, the state variables, the rWLAV objective, the IVREN network constraints, and the measurement equations define the baseline DSSE problem, following the approach in~\cite{Vanin2022}. The following subsection extends this formulation to enable
joint state and transformer tap estimation.

\subsubsection{\textbf{State Vector Augmentation for Tap Estimation}}
\label{subsec:state_vector_augmentation}

The proposed method includes the transformer tap ratios directly in the
DSSE optimization variable vector. Let \(n_t\) denote the number of MV/LV
transformers with unknown tap ratios. Their tap ratio variables are
represented by
\begin{equation}
    t =
    \begin{bmatrix}
        t_1 & t_2 & \cdots & t_{n_t}
    \end{bmatrix}^{T}.
    \label{eq:tap_vector}
\end{equation}
The augmented state vector is then \(x_a=[x^{T}\;t^{T}]^{T}\), and the measurement model becomes \(z=h(x,t)+e\).

The SVA changes only the set of unknowns: the rWLAV objective and the relaxations~\eqref{eq:rwlav_relaxation_pos}--\eqref{eq:rwlav_relaxation_neg} remain the same, but the residuals now depend on both the electrical state and the tap ratios, i.e., \(h_i(x)\) is replaced by \(h_i(x,t)\). Additional constraints are introduced below to represent the transformer tap ratios.

The tap variables enter the DSSE model through the voltage and current
relations of the MV/LV transformer branches. For phase \(\phi \in \{a,b,c\}\), these relations
are written as
\begin{align}
    V_1^{\mathrm{re},\phi} &= \frac{a_0}{t}\, V_2^{\mathrm{re},\phi},
    &V_1^{\mathrm{im},\phi} &= \frac{a_0}{t}\, V_2^{\mathrm{im},\phi},
    \label{eq:transformer_voltage_re}\\
    I_2^{\mathrm{re},\phi} &= \frac{a_0}{t}\, I_1^{\mathrm{re},\phi},
    &I_2^{\mathrm{im},\phi} &= \frac{a_0}{t}\, I_1^{\mathrm{im},\phi}.
    \label{eq:transformer_current_im}
\end{align}

Each three-phase transformer is associated with a common tap position, since virtually all off-load MV/LV mechanical tap changers act jointly rather than independently on each phase. For transformer $i$, a single scalar variable $t_i$ is used, shared across phases $\phi \in \{a,b,c\}$ in \eqref{eq:transformer_voltage_re}--\eqref{eq:transformer_current_im}.

The following two subsections present the continuous and discrete SVA
variants, which differ in how these tap variables are treated within
the augmented formulation.
\subsubsection{\textbf{Continuous SVA}}
\label{subsec:continuous_sva}
In the continuous SVA formulation, each tap variable is constrained to
remain within the admissible tap range,
\begin{equation}
    t_i^{\min}
    \leq
    t_i
    \leq
    t_i^{\max},
    \qquad
    i=1,\ldots,n_t.
\end{equation}

Because physical tap changers operate at discrete positions,
the continuous tap estimate obtained after convergence of the joint
state- and parameter-estimation problem is mapped to the nearest
admissible discrete tap position:
\begin{equation}
    \hat{t}_{i,\mathrm{disc}}
    =
    \underset{\tau \in \mathcal{T}_i}{\arg\min}
    \left|\hat{t}_i-\tau\right|,
\end{equation}
where \(\mathcal{T}_i\) denotes the discrete tap set of transformer \(i\).

\subsubsection{\textbf{Discrete SVA}}
The discrete SVA formulation follows the same augmented DSSE problem as
the continuous formulation, but restricts the transformer tap ratios to
their discrete admissible values. Each tap ratio is expressed as an
affine function of an integer step variable,
\begin{equation}
    t_i = \tau_1 + \Delta t\, n_i,
    \qquad n_i \in \{0,1,\ldots,K-1\},
    \qquad i=1,\ldots,n_t,
    \label{eq:discrete_tap_set}
\end{equation}
where \(\tau_1\) is the lowest admissible tap ratio, \(\Delta t\) is the
tap step size, and \(K\) is the number of equally spaced admissible tap
positions. The step variable \(n_i\) is common to the three phases of transformer
\(i\), consistent with the joint three-phase operation of the tap changer.

This formulation turns the augmented rWLAV problem into a mixed-integer
nonlinear program (MINLP). The MINLP is solved using Juniper~\cite{Juniper}, with Ipopt~\cite{Ipopt}
solving the nonlinear subproblems.

The MINLP can optionally be warm-started with the continuous SVA
solution. The continuous SVA problem of
Section~\ref{subsec:continuous_sva} is solved first, and the resulting tap
estimate of each transformer is rounded to the nearest admissible step
and clipped to the admissible range.
Warm-starting thus provides a better initial point at the
cost of an additional continuous solve.

\subsection{Benchmark Methods}
\label{subsec:residual_benchmarks}

Residual-based search methods estimate transformer tap positions by fixing a candidate tap configuration in the network model, solving the DSSE problem described above, and using the resulting value of the objective~\eqref{eq:rwlav_objective}, i.e., the weighted absolute residual sum, as a consistency measure. The tap configuration with the lowest objective value is then selected.

Two residual-based benchmarks are considered in this work:
exhaustive brute-force search and greedy search. Both methods require repeated DSSE evaluations, but differ in how candidate tap configurations are selected and evaluated.

\subsubsection{\textbf{Brute-Force Search}}

The brute-force search evaluates all possible combinations of
transformer tap positions. Peppanen et al.~\cite{Peppanen2015} applied
brute-force search to distribution system PE and
identified it as useful for validating more sophisticated methods on
small test networks.

If each transformer has \(K\) admissible tap positions and \(n_t\)
transformers have unknown tap positions, the number of required DSSE
evaluations is
\begin{equation}
    N_{\mathrm{BF}} = K^{n_t}.
    \label{eq:bruteforce_complexity}
\end{equation}
This number grows exponentially with the number of transformers, making brute-force search impractical for realistically sized MV/LV networks.
\subsubsection{\textbf{Greedy Search}}

The greedy search reduces the computational burden of exhaustive search
by exploring the tap configuration space locally, inspired by the
approach in~\cite{Hosseini2025}. Starting from an initial tap
configuration, local tap changes are evaluated for each transformer
individually. In each iteration, the neighboring configuration with the largest reduction in the DSSE objective is accepted, until no neighbor improves it by more than a small tolerance \(\epsilon\), i.e., until a local optimum with respect to single-step tap changes is reached.

\begin{figure}[H]
    \centering
    \includegraphics[width=0.5\textwidth]{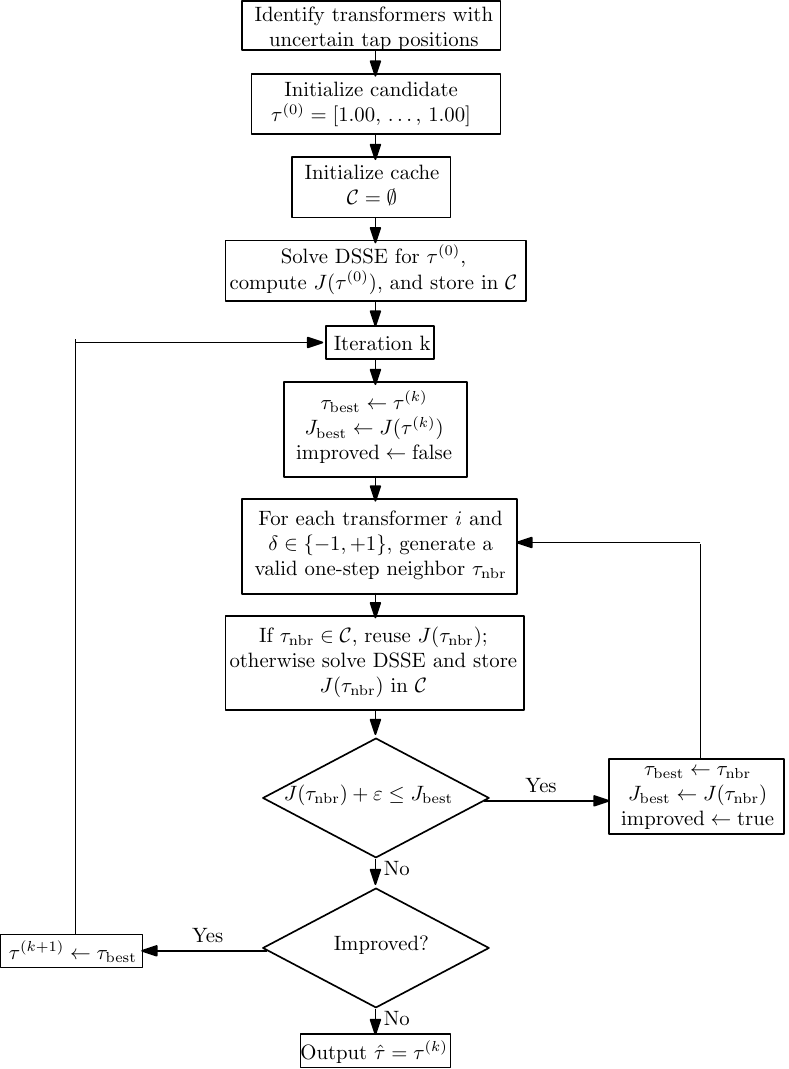}
    \caption{Flowchart of the greedy search method.}
    \label{fig:greedy_flowchart}
\end{figure}

Fig.~\ref{fig:greedy_flowchart} summarizes the iterative greedy search
procedure. Here, \(\tau^{(k)}\) denotes the
tap configuration vector at iteration \(k\), and
\(\tau_{\mathrm{nbr}}\) denotes a valid neighboring configuration
obtained by moving the tap of transformer \(i\) one admissible position
in direction \(\delta \in \{-1,+1\}\), i.e., \(n_i \to n_i+\delta\) in~\eqref{eq:discrete_tap_set}, within \(\{0,\ldots,K-1\}\). The function \(J(\tau)\) is the
DSSE objective value~\eqref{eq:rwlav_objective} obtained with configuration \(\tau\), while
\(\tau_{\mathrm{best}}\) denotes the best configuration found during
the current iteration. The cache \(\mathcal{C}\) stores previously
evaluated configurations and their objective values, and
\(\epsilon=10^{-6}\) is a numerical tolerance used to disregard
negligible objective value differences.

Compared with brute-force search, greedy search avoids enumerating all tap combinations and is therefore more scalable. However, as it accepts only locally improving changes, it is not guaranteed to find the global minimum.

\section{Test Setup}
\label{sec:test_setup}

\subsection{Network Model and Dataset}
The case study is built on a realistic Australian MV feeder with associated LV feeders, released by Geth et al. in OpenDSS format~\cite{GethDataset}. The dataset represents one radial 11~kV suburban MV feeder with 33 associated LV feeders, including detailed network topology, line, load, customer, switch, and transformer data, as well as model refinements such as explicit neutral grounding and single-phase customer allocation. Only LV feeders with connected loads are retained, yielding an integrated MV/LV network with 30 active LV feeders and thus 30 MV/LV transformers. Openly available integrated MV/LV datasets of comparable detail are scarce, which makes this dataset particularly suitable for the present study. The main characteristics of the network are summarized in Table~\ref{tab:dataset_summary}.

\begin{table}[H]
\caption{Summary of the Australian MV/LV Dataset Used in This Study.}
\label{tab:dataset_summary}
\centering
\scriptsize
\setlength{\tabcolsep}{8pt}
\renewcommand{\arraystretch}{1.0}
\adjustbox{max width=\textwidth}{%
\begin{tabular}{lll}
\toprule
\textbf{Category} & \textbf{Parameter} & \textbf{Value} \\
\midrule
Grid topology 
& MV/LV buses & 328/3084 \\
& MV configuration & 3-phase 3-wire, radial \\
& LV configuration & 3-phase 4-wire, radial \\
& Voltage levels & 11~kV / 0.433~kV \\
\midrule
Transformers 
& MV/LV transformers & 30 \\
& Tap changer type & Off-load \\
& Tap ratio range & $0.95$--$1.05$ in $2.5\%$ steps \\
\midrule
Network size 
& MV/LV lines & 327/3054 \\
& MV/LV line length & 8.29~km / 62.66~km \\
& LV load buses & 1255 \\
\bottomrule
\end{tabular}%
}
\end{table}
\subsection{Measurement Test Cases}
\label{subsec:measurement_testcases}
Four measurement scenarios, denoted Test Cases (TC) 1 to 4, are
considered to evaluate the influence of measurement availability on the
proposed tap estimation method. These scenarios span the range of telemetry deployment levels
currently found in MV/LV distribution networks. According to the Flemish
DSO, monitoring at MV substations and switching stations is already
close to universal, whereas digitalization of secondary (MV/LV)
substations and customer-level smart metering is still ongoing, with
most secondary substations not yet telemonitored today.\footnote{Fluvius, \emph{Investeringsplan 2026--2035}, approved version, 2025, pp.~90--91. \url{https://over.fluvius.be/nl/publicatie/investeringsplan-2026-2035-versie-goedgekeurd-vlaamse-nutsregulator}}
Even where substation telemetry is present, however, the resulting data
is not always transmitted or shared in full detail: communication
bandwidth and data processing infrastructure remain limiting factors for
utilities~\cite{Daki2017}, and detailed measurements may additionally be
aggregated before sharing to avoid disclosing individual households'
consumption patterns.\footnote{European Data Protection Supervisor, ``TechDispatch \#2: Smart Meters in Smart Homes,'' 2020. \url{https://www.edps.europa.eu/data-protection/our-work/publications/techdispatch/techdispatch-2-smart-meters-smart-homes_en}} These two factors, digitalization
progress and the extent of data sharing, determine the
measurement ``richness'' that can realistically be assumed for a given
feeder. TC1 to TC4 are designed to span this range, from customer-level
smart metering to aggregated substation-level measurements only, so that
the resulting tap estimation accuracy reflects what a DSO can actually
expect to achieve given its measurement setup.

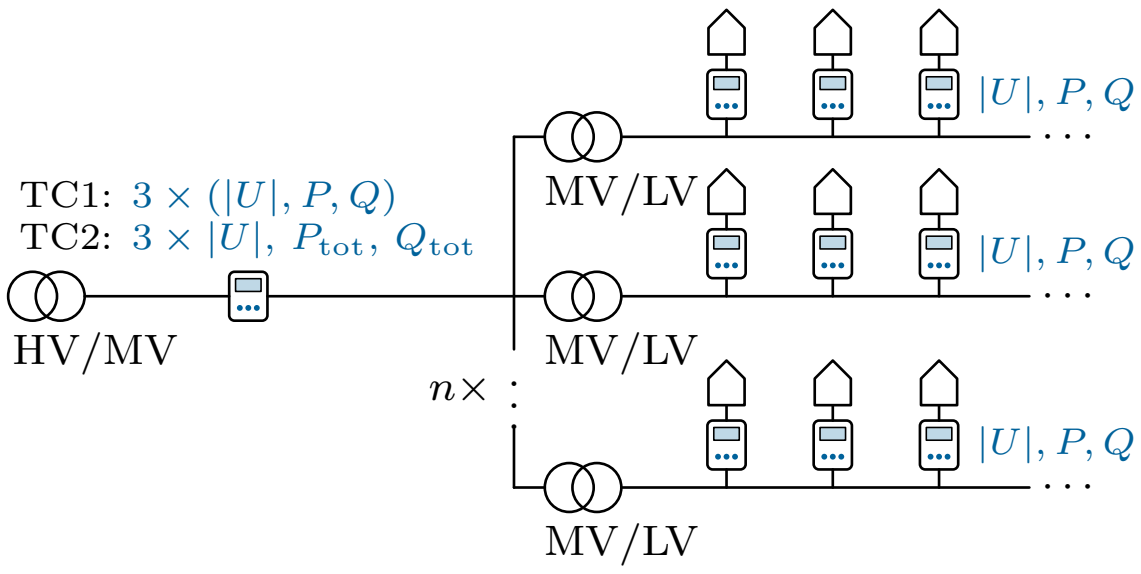
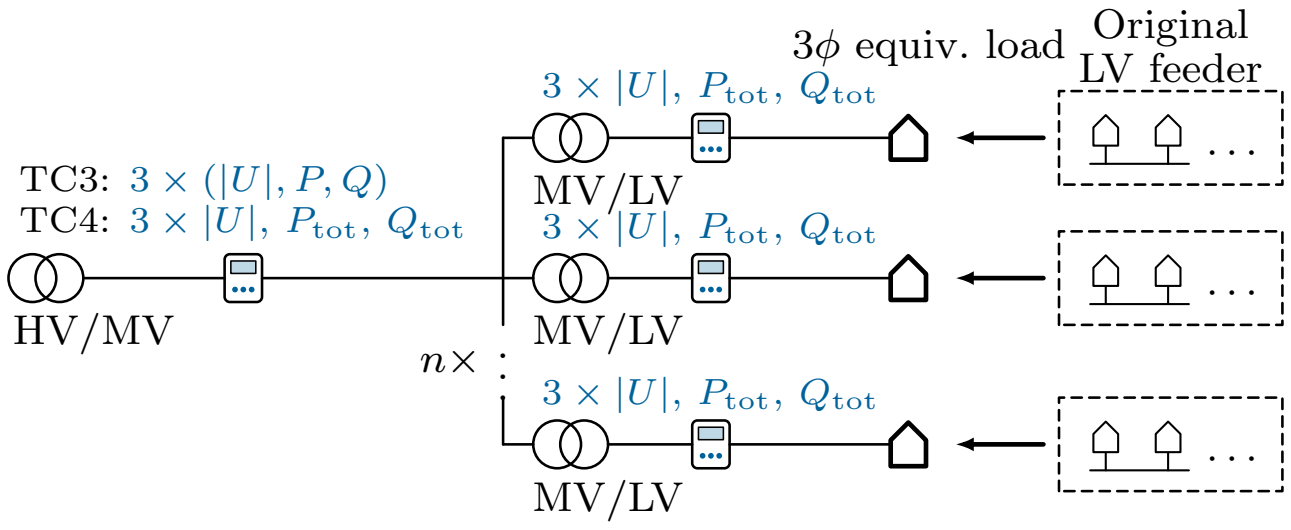
\begin{figure}[H]
    \centering

    \begin{subfigure}[t]{0.48\textwidth}
        \centering
        \adjustbox{max width=\linewidth}{
\begin{tikzpicture}[tc/base, x=1pt, y=1pt]
  \pic (hv) at (12,0) {trafo};
  \node[tc/lab, anchor=north west] at (4.4,-5.5) {HV/MV};
  \pic (m0) at (50,0) {meter};
  \draw (hv-e) -- (m0-w) (m0-e) -- (100,0);
  \node[tc/meas, above=6pt, align=left] at (50,0)
    {\textcolor{black}{TC1:} $3\times(\lvert U\rvert,P,Q)$\\
     \textcolor{black}{TC2:} $3\times\lvert U\rvert,\,P_{\mathrm{tot}},\,Q_{\mathrm{tot}}$};
  \draw (100,30) -- (100,-10) (100,-25) -- (100,-36);
  \node at (100,-17.5) {$\vdots$};
  \node[anchor=east, inner sep=1pt] at (97,-17.5) {$n\times$};
  \foreach \y in {30,0,-36}{
    \pic (t) at (113,\y) {trafo};
    \draw (100,\y) -- (t-w) (t-e) -- (197,\y);
    \node[tc/lab, anchor=north west] at (104.4,\y-5.5) {MV/LV};
    \foreach \x in {140,160,180}{
      \pic (m) at (\x,\y+8) {meter};
      \draw (\x,\y) -- (m-s) (m-n) -- (\x,\y+15.5);
      \pic at (\x,\y+15.5) {house};
    }
    \node[anchor=west, inner sep=1pt] at (198,\y) {$\cdots$};
    \node[tc/meas, anchor=west] at (186,\y+8) {$\lvert U\rvert,P,Q$};
  }
\end{tikzpicture}%
}
        \caption{TC1 and TC2}
        \label{fig:testcase12}
    \end{subfigure}
    \hfill
    \begin{subfigure}[t]{0.48\textwidth}
        \centering
        \adjustbox{max width=\linewidth}{
\begin{tikzpicture}[tc/base, x=1pt, y=1pt]
  \pic (hv) at (12,0) {trafo};
  \node[tc/lab, anchor=north west] at (4.4,-5.5) {HV/MV};
  \pic (m0) at (50,0) {meter};
  \draw (hv-e) -- (m0-w) (m0-e) -- (100,0);
  \node[tc/meas, above=6pt, align=left] at (50,0)
    {\textcolor{black}{TC3:} $3\times(\lvert U\rvert,P,Q)$\\
     \textcolor{black}{TC4:} $3\times\lvert U\rvert,\,P_{\mathrm{tot}},\,Q_{\mathrm{tot}}$};
  \draw (100,27) -- (100,-9) (100,-23) -- (100,-32);
  \node at (100,-16) {$\vdots$};
  \node[anchor=east, inner sep=1pt] at (97,-16) {$n\times$};
  \foreach \y in {27,0,-32}{
    \pic (t) at (113,\y) {trafo};
    \node[tc/lab, anchor=north west] at (104.4,\y-5.5) {MV/LV};
    \pic (m) at (140,\y) {meter};
    \draw (100,\y) -- (t-w) (t-e) -- (m-w) (m-e) -- (174.6,\y);
    \node[tc/meas, above=5pt] at (140,\y)
      {$3\times\lvert U\rvert,\,P_{\mathrm{tot}},\,Q_{\mathrm{tot}}$};
    \pic[line width=0.9pt] at (178,\y-4.2) {house};
    \draw[-{Latex[length=3.6pt]}, line width=0.9pt] (204,\y) -- (187,\y);
    \draw[dash pattern=on 2pt off 1.4pt] (207,\y-9) rectangle (250,\y+9);
    \draw[line width=0.4pt] (213,\y-5) -- (232,\y-5);
    \foreach \x in {216,228}{
      \draw[line width=0.4pt] (\x,\y-5) -- (\x,\y-1.5);
      \pic[scale=0.7, line width=0.4pt] at (\x,\y-1.5) {house};
    }
    \node[inner sep=0pt] at (241,\y-3) {$\cdots$};
  }
  \node[tc/lab, anchor=south] at (182,27+12.5) {$3\phi$ equiv.\ load};
  \node[tc/lab, anchor=south] at (228.5,27+9.5) {Original\\[-1pt] LV feeder};
\end{tikzpicture}%
}
        \caption{TC3 and TC4}
        \label{fig:testcase34}
    \end{subfigure}

    \caption{Overview of the four measurement scenarios considered in this work.}
    \label{fig:testcases_all}
\end{figure}

\subsubsection{\textbf{Test Cases 1 and 2}}
This pair represents the most measurement-rich scenarios. LV smart
meters provide phase-to-neutral voltage magnitudes together with active
and reactive power injections at each customer connection point. In
TC1, three-phase voltage and power measurements, measured independently
per phase, are additionally available at the HV/MV substation, whereas TC2 retains the per-phase voltage
measurements but aggregates the active and reactive power to a single
value. The corresponding
measurement placement is shown in Fig.~\ref{fig:testcase12}.

\subsubsection{\textbf{Test Cases 3 and 4}}
This pair assumes measurements at the LV side of each MV/LV transformer
instead of at individual customer connection points, comprising per-phase voltage magnitudes and aggregated active and reactive power at the transformer level. To represent this setup, the network model used
for the SE is reduced to a transformer-level equivalent: the original
LV feeder behind each MV/LV transformer is replaced by a single
equivalent three-phase load at the transformer LV bus. Tap estimation is
performed on this reduced model, in which the LV customers are not
explicitly represented while the MV/LV transformers and their tap
variables remain included. In TC3, the detailed HV/MV substation
measurements of TC1 are retained, whereas TC4 reduces these to
aggregated active and reactive power only, making it the least
measurement-rich scenario considered. The corresponding measurement
placement is shown in Fig.~\ref{fig:testcase34}.
\subsection{Measurement Noise Modeling}
\label{subsec:measurement_noise}
Synthetic measurements are generated from the network power flow
solutions by adding zero-mean Gaussian noise to the ground truth values of
$P$, $Q$, and $\lvert U\rvert$. Following the relative
measurement uncertainties reported in~\cite{Deakin2024}, the standard
deviations of the voltage magnitude, active power, and reactive power
measurements are:
\begin{equation}
    \sigma_{|U|}
    =
    0.5\,\sigma_{P}
    =
    0.25\,\sigma_{Q}.
    \label{eq:measurement_noise_ratio}
\end{equation}

The maximum measurement error is assumed to correspond to three times the
standard deviation, as is common practice in the SE
literature~\cite{Vanin2022,Muscas2014}, such that
\begin{equation}
    \sigma_{|U|}
    =
    \frac{e_{|U|}^{\max}}{3}.
    \label{eq:voltage_noise_std}
\end{equation}

In the numerical analyses, values of $e_{|U|}^{\max}$ between $1\%$ and $5\%$ are considered. For each Monte Carlo (MC) run, new measurement errors are sampled
independently.

\subsection{Simulation and Evaluation Workflow}
\label{subsec:simulation_workflow}

\begin{figure}[H]
    \centering
    \includegraphics[width=\textwidth]{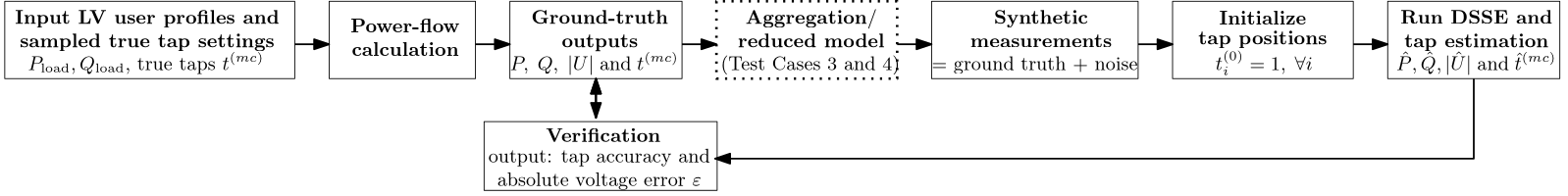}
    \caption{Simulation and evaluation workflow for each MC run; superscript $(\mathrm{mc})$ denotes quantities of a single run.}
    \label{fig:study_workflow}
\end{figure}

The complete simulation and evaluation workflow is summarized in Fig.~\ref{fig:study_workflow}. For each MC run, a randomly sampled true tap position for each MV/LV transformer is used as input to a power flow calculation, which yields the ground-truth network state and true tap ratios. Depending on the considered measurement test case, the relevant quantities are extracted and, for TC3 and TC4, aggregated using the reduced network model; Gaussian noise is then added as described in Section~\ref{subsec:measurement_noise} to obtain the synthetic measurements. All tap variables are initialized at the nominal value, $t_i^{(0)}=1$, $\forall i$. Finally, the estimated voltage magnitudes and tap positions are compared against the ground truth to obtain the tap estimation accuracy and the absolute voltage error $\varepsilon$.

\section{Results and Discussion}
\label{sec:results}

\subsection{Accuracy of the Continuous SVA Method}

This case study evaluates the tap estimation accuracy of the proposed continuous SVA method on the full 30-transformer network. The method is tested for the four measurement test cases of Section~\ref{subsec:measurement_testcases} and for five different measurement noise levels. For each combination, 50 MC runs are performed. The reported accuracy is the mean percentage of correctly estimated transformer tap positions over the 50 runs, and the uncertainty denotes the corresponding standard deviation in percentage points. The results are shown in Table~\ref{tab:continuous_tap_accuracy}.

\begin{table}[H]
\caption{Continuous SVA Tap Estimation Accuracy [\%]: Mean (Standard Deviation) Over 50 MC Runs.}
\label{tab:continuous_tap_accuracy}
\centering
\scriptsize
\setlength{\tabcolsep}{5pt}
\renewcommand{\arraystretch}{1.0}
\adjustbox{max width=\textwidth}{%
\begin{tabular}{cccccc}
\toprule
 & \multicolumn{5}{c}{Voltage magnitude noise standard deviation \(\sigma_{|U|}\) [p.u.]} \\
\cmidrule(lr){2-6}
Test Case
 & \(0.0033\)
 & \(0.0067\)
 & \(0.0100\)
 & \(0.0133\)
 & \(0.0167\) \\
\midrule
 1 & 99.5 (1.2) & 98.5 (2.2) & 99.6 (1.1) & 98.7 (1.6) & 91.2 (11.6) \\
 2 & 99.2 (1.6) & 99.1 (1.7) & 98.9 (1.6) & 95.3 (11.0) & 91.6 (9.0) \\
 3 & 97.4 (1.4) & 97.4 (1.4) & 96.5 (2.8) & 94.0 (5.9) & 88.7 (9.0) \\
 4 & 97.4 (1.4) & 95.8 (1.9) & 67.7 (4.9) & 37.4 (6.7) & 28.4 (7.3) \\
\bottomrule
\end{tabular}}
\end{table}

The table shows that the proposed continuous SVA method achieves high tap estimation accuracy in most measurement test cases for low noise levels. In TC1 and TC2, where customer-level smart meter measurements are available, the accuracy remains between \(90\%\) and \(100\%\) over the whole range of noise levels, indicating that these measurements provide sufficient information to identify most of the transformer tap positions reliably.

Overall, the results highlight the dependence on measurement availability and noise. Accuracy decreases as the measurement configuration becomes less informative and the noise level increases. This degradation is most pronounced in TC4 at high noise levels, where customer-level measurements are absent and only aggregated upstream power information is available. These results show utilities the tap estimation accuracy to expect given their own measurement setup.
\subsection{Comparison with Benchmark Methods}
\label{subsec:benchmark_comparison}

This case study compares the proposed continuous SVA method with
residual-based search methods and the discrete SVA method. The comparison evaluates both tap estimation accuracy and computational effort, expressed by the mean solve time and the mean number of SE runs. For the warm-started discrete SVA, the solve time includes the preceding continuous SVA solve. Both comparisons are performed using the measurement placement of TC1, as this configuration reflects the direction in which measurement
infrastructure is expected to evolve.
\subsubsection{\textbf{Accuracy}}
The first comparison is performed on a smaller section of the full network
with only three unknown MV/LV transformer taps. This
smaller network is used because the brute-force search space grows
exponentially with the number of transformers, as per~\eqref{eq:bruteforce_complexity},
making the full 30-transformer network unsolvable in acceptable time. For each method, 50 MC runs are performed at each noise level to evaluate the tap estimation accuracy (Table~\ref{tab:benchmark_comparison}).

\begin{table}[H]
\caption{Comparison of Tap Estimation Accuracy [\%] on the Reduced Network With Three Transformers: Mean (Standard Deviation) Over 50 MC Runs.}
\label{tab:benchmark_comparison}
\centering
\scriptsize
\setlength{\tabcolsep}{2pt}
\renewcommand{\arraystretch}{1.05}
\adjustbox{max width=\textwidth}{%
\begin{tabular}{lccccc}
\toprule
Method
& \multicolumn{5}{c}{\(\sigma_{|U|}\) [p.u.]}
\\
\cmidrule(lr){2-6}
 & \(0.0033\)
 & \(0.0067\)
 & \(0.0100\)
 & \(0.0133\)
 & \(0.0167\)
 \\
\midrule
Continuous SVA
& 96.7 (10.1)
& 98.0 (8.0)
& 84.7 (20.4)
& 87.3 (17.7)
& 76.0 (19.1)
\\
Brute-force search
& 100.0 (0.0)
& 90.7 (15.1)
& 73.3 (26.9)
& 71.3 (24.3)
& 68.7 (27.3)
\\
Greedy search
& 99.3 (4.7)
& 67.3 (31.9)
& 43.3 (33.8)
& 46.0 (31.5)
& 48.0 (27.9)
\\
Discrete SVA
& 90.7 (28.6)
& 82.0 (33.1)
& 68.7 (41.2)
& 62.7 (40.8)
& 64.0 (38.6)
\\
Discrete SVA + warm start
& 100.0 (0.0)
& 96.7 (10.1)
& 95.3 (11.7)
& 89.3 (17.1)
& 76.7 (27.1)
\\
\bottomrule
\end{tabular}%
}
\end{table}

The table shows that the proposed continuous SVA method maintains
competitive accuracy across the considered noise levels. At the lowest
noise level, both residual-based search methods recover the tap positions
accurately and outperform the continuous SVA method. However, as the measurement noise increases, the tap configuration
with the lowest objective value no longer necessarily matches the
true tap positions, so the accuracy of both residual-based search
methods decreases. This affects even brute-force search, whose best-fitting configuration is not necessarily the true tap configuration. Greedy search is affected even more, since it can
additionally settle on a local optimum, explaining its markedly lower accuracy and higher variability.

Without warm start, the discrete SVA method is less accurate than the
continuous SVA method at all noise levels and shows large standard
deviations, likely because the nonconvex MINLP can terminate in a local optimum when initialized at \(t_i^{(0)}=1\). With warm start, the accuracy improves at every noise level and reaches \(100\%\) at the lowest noise level, where it matches brute-force search. At higher noise levels, it outperforms brute-force search and is the most accurate of all methods, indicating that the continuous estimate provides an informative starting point for the discrete search. Combining the two
proposed methods thus yields the most accurate tap estimation at most noise levels on this
reduced network.

\subsubsection{\textbf{Scalability}}

To assess scalability, a second comparison is performed in which the network size increases, and thus the number of unknown MV/LV transformer taps is increased from one to five, and further to the full network of 30 transformers. For each network size, ten MC runs are carried out using a fixed voltage magnitude
noise standard deviation of \(\sigma_{|U|}=0.0033\)~p.u. A time limit of 3~h per run is imposed. The reported accuracy, number of SE runs, and solve time are averaged over these ten runs. The results, summarized in Table~\ref{tab:comparison2}, show how the computational effort evolves as the number of unknown transformer taps increases.
\begin{table}[H]
\caption{Scalability Comparison.}
\label{tab:comparison2}
\centering
\scriptsize
\setlength{\tabcolsep}{2pt}
\renewcommand{\arraystretch}{1.05}
\adjustbox{max width=\textwidth}{%
\begin{tabular}{llcccccc}
\toprule
\textbf{Method}
& \textbf{Metric}
& \multicolumn{6}{c}{\textbf{\# Transformers}} \\
\cmidrule(lr){3-8}
& & 1 & 2 & 3 & 4 & 5 & 30 \\
\midrule

Continuous SVA
& Accuracy [\%]
& 100.0 & 100.0 & 90.0 & 100.0 & 88.0 & 99.0 \\
& Solve time [s]
& 4.81 & 9.05 & 8.15 & 8.66 &  9.24 & 466.68 \\

\midrule
Brute-force search
& Accuracy [\%]
& 100.0 & 100.0 & 100.0 & 95.0 & \textit{Limit} & \textit{Limit} \\
& Solve time [s]
& 17.17 & 233.78 & 976.37 & 5299.62 & \textit{Limit} & \textit{Limit} \\

\midrule
Greedy search
& Accuracy [\%]
& 100.0 & 100.0 & 100.0 & 95.0 & 98.0 & \textit{Limit} \\
& Solve time [s]
& 13.25 & 102.47 & 188.62 & 326.57 &  497.36 & \textit{Limit} \\
& SE runs
& 3.9 & 11.4 & 23.0 & 37.8 & 57.8 & \textit{Limit} \\

\midrule
Discrete SVA
& Accuracy [\%]
 & 100.0 & 100.0 & 100.0 & 95.0   & 94.0   & 99.0 \\
& Solve time [s]
 & 8.76  & 37.70 & 43.98 & 112.25 & 160.44 & 6075.64 \\

\midrule
Discrete SVA + warm start
& Accuracy [\%]
& 100.0 & 100.0 & 100.0 & 100.0  & 100.0  & 99.3 \\
& Solve time [s]
 & 10.77 & 44.12 & 62.01 & 220.31 & 268.15 & 7155.65 \\
\bottomrule
\end{tabular}%
}
\end{table}

It can be seen that all methods maintain high
tap estimation accuracy. The continuous SVA solve time remains well within the imposed 3-hour limit across all network sizes, reaching only 466.68~s even for the full 30-transformer network. In contrast, the computational effort of the greedy and brute-force search methods increases steadily, the latter becoming impractical already at five transformers, where none of the ten MC runs completed within the imposed 3-hour limit per run, as is also the case at 30 transformers; these cases are reported as \textit{Limit} in Table~\ref{tab:comparison2}. Greedy search displays a similar behavior. Unlike the proposed continuous SVA method, neither benchmark method scales to networks of this size.

Both discrete SVA variants remain tractable for the 30-transformer network, and are faster than greedy search for one to five transformers. They are, however, much slower than the continuous SVA method, especially for larger networks. Warm starting yields the highest accuracy, matching or exceeding all other methods at every network size, while the discrete SVA without warm start is comparable in accuracy to the continuous SVA. However, warm starting further increases the solve time, from three transformers onward by more than the cost of the additional continuous solve, possibly because the discrete solver spends more effort proving the optimality of the better solution it starts from. Since tap estimation is a one-off calibration step, this additional computational cost may be acceptable when maximal accuracy is required, whereas the continuous SVA method remains preferable for fast estimates.
\subsection{DSSE Accuracy and Voltage Limit Violation Detection}
\label{subsec:voltage_estimation_and_limit_detection}

This case study evaluates how tap position errors affect the downstream DSSE accuracy and voltage limit violation detection, and whether the proposed tap estimation method can mitigate these effects. The study is performed on the full network with 30 MV/LV transformers using the measurement placement TC1.
\subsubsection{\textbf{DSSE Accuracy}}
In each MC run, the true tap positions are randomly sampled and used to generate the ground-truth voltages and the synthetic measurements, as described in Section~\ref{subsec:simulation_workflow}. Two DSSE cases are then compared on the same measurements: (1) DSSE with taps incorrectly fixed at nominal, \(t=1\); and (2) DSSE with the proposed continuous SVA method, with taps initialized at \(t=1\) and estimated jointly with the state.

\begin{figure}[H]
    \centering  \includegraphics[width=0.7\textwidth,trim=8 6 8 6,clip]{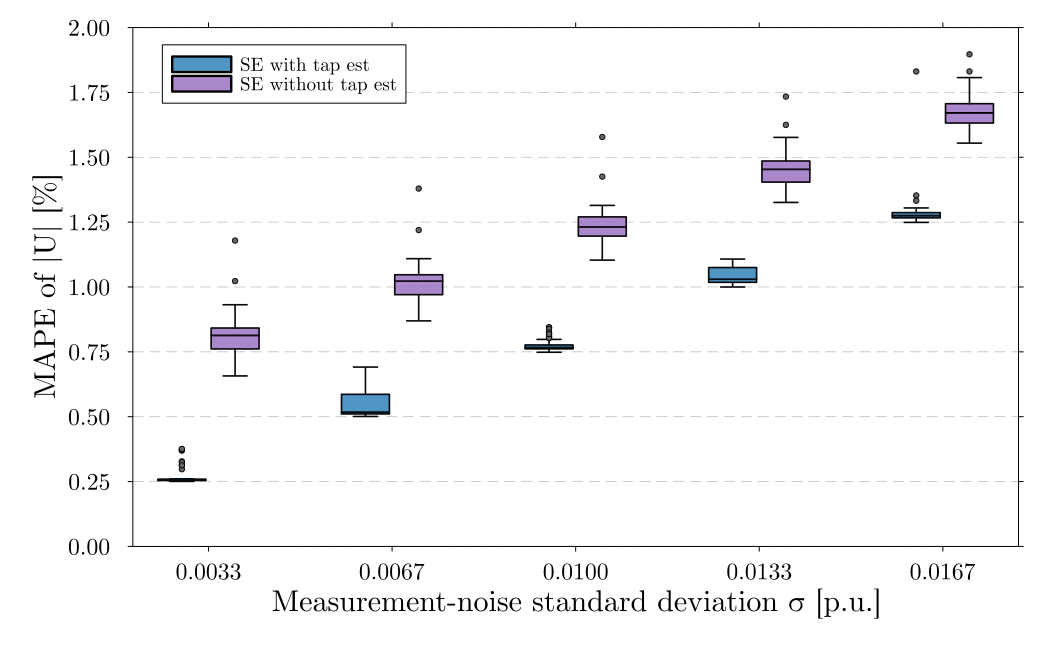}
    \caption{Impact of tap estimation on voltage magnitude MAPE.}
    \label{fig:cs2_mape}
\end{figure}

The voltage estimation error is quantified using the mean absolute percentage error (MAPE) of the voltage magnitudes, computed over all buses and phases with respect to the ground-truth power flow voltages and averaged over 50 MC runs per noise level. The errors across the considered measurement noise levels are shown in Fig.~\ref{fig:cs2_mape}.

Fig.~\ref{fig:cs2_mape} shows that DSSE without tap estimation
consistently produces a substantial voltage magnitude error, whereas the
proposed joint DSSE and tap estimation achieves considerably lower MAPE across all
noise levels.

\subsubsection{\textbf{Voltage Limit Violation Detection}}

Finally, the impact of tap correction on voltage limit violation detection is
evaluated in a time-series setting using a voltage magnitude noise
standard deviation of \(\sigma_{|U|}=0.0067\)~p.u. The time series covers a 24-hour period with a 15-minute resolution. All network loads
are assigned the same daily load profile shape, and the overall loading
level is scaled such that the network operates close to the admissible
voltage limits. For each transformer, the true tap position is randomly
selected and kept fixed over the complete time series. A power flow is then run per time step to define the ground truth condition.

\begin{figure}[H]
    \centering
    \includegraphics[width=\textwidth]{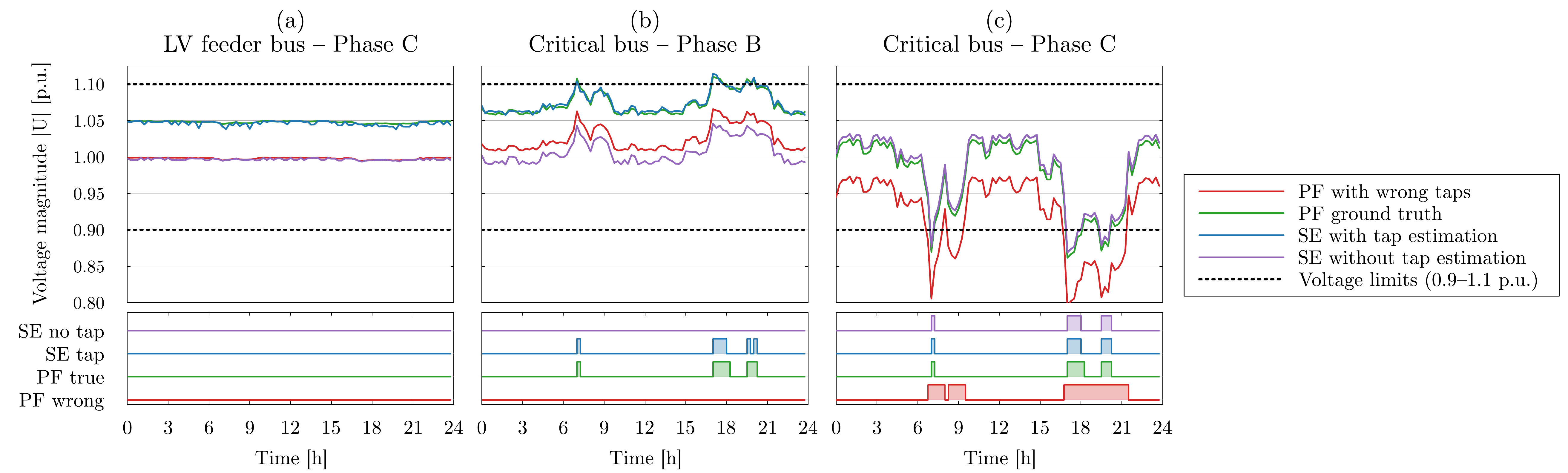}
    \caption{Impact of tap correction on voltage limit violation detection: (a) a
    transformer LV bus without local measurement, and (b)--(c) the critical
    LV bus, for the unmeasured and measured phase respectively.}
    \label{fig:voltage_detection_concept}
\end{figure}
Four cases are compared: the ground-truth power flow, a power flow
with all taps incorrectly fixed at \(t=1\), DSSE with the taps fixed
at their nominal value (i.e., without tap estimation), and DSSE with
the proposed continuous tap estimation method.

At each time step, the resulting voltage magnitudes are checked
against the admissible range of \(0.90\)--\(1.10\)~p.u., corresponding to the \(\pm10\%\) voltage band of EN~50160~\cite{EN50160}.
Fig.~\ref{fig:voltage_detection_concept}(a) shows the transformer LV
bus (Phase C), where no limit violations occur. Even here, however, it is already noticeable that
the power flow with wrong taps and DSSE without tap estimation lie
close together and offset from the ground truth, while DSSE with tap
estimation tracks the ground truth closely.

Fig.~\ref{fig:voltage_detection_concept}(b)--(c) zoom in on a critical
bus where the voltage repeatedly approaches the admissible limits, for
the unmeasured (Phase B) and measured (Phase C) case respectively,
with the lower panels indicating detected violations. Here, DSSE without tap estimation performs very differently depending on
whether the phase is directly measured: on the measured Phase C
(Fig.~\ref{fig:voltage_detection_concept}(c)), the
local measurement ``anchors'' the estimate despite the incorrect tap
assumption, and the undervoltage violation is still correctly
detected; on the unmeasured Phase B
(Fig.~\ref{fig:voltage_detection_concept}(b)), the estimate deviates more
strongly, and the overvoltage violations are missed. This illustrates that
the network-wide MAPE increase observed without tap estimation
(Fig.~\ref{fig:cs2_mape}) can be particularly harmful at unmonitored
phases, where no local measurement compensates for the incorrect tap, making the estimate less trustworthy there.

DSSE with the proposed tap estimation closely follows the ground
truth on both phases and correctly detects violations. Moreover, as off-load taps rarely change, a single estimate remains valid over extended periods. The plain power flow with wrong taps, in contrast, performs worst: without any measurement-based correction, an
incorrect tap assumption can produce both false positives and
false negatives, depending on the phase and time of day. Correcting the tap positions is therefore crucial for any downstream physics-based ANM decision that relies on, e.g., power flow calculations.

In an ANM context, violations are typically mitigated by activating
flexible resources at a cost to the DSO~\cite{EDSO2022}. A false
positive therefore causes unnecessary activation cost, while a false
negative leaves the network exposed. Accurate tap information thus directly
affects how reliably and cost-effectively flexibility can be dispatched.
\section{Conclusion}
\label{sec:conclusion}

This paper presented a scalable method that lets DSOs verify and correct
transformer tap positions from realistically available measurements, without
field inspections. By augmenting the DSSE state vector with the tap ratios,
the network state and the taps are estimated jointly in a single optimization
problem, avoiding the repeated DSSE evaluations of search-based methods.

Both the continuous and discrete variants remain tractable, unlike search-based methods, whose computational cost grows rapidly with the number of transformers. The continuous variant is the fastest, requiring under 8 minutes, whereas the discrete variant, particularly when warm-started, achieves the highest accuracy at a considerably higher computational cost. The accuracy of the continuous variant depends on measurement placement and noise, indicating which measurement upgrades utilities should prioritize.

Correcting the taps reduces voltage estimation errors and improves voltage limit violation detection, on which ANM decisions rely. For utilities, the method offers a practical, low-cost way to correct tap records using measurements they already have or plan to deploy, enabling more reliable monitoring and more cost-effective use of flexibility. Future work includes validation with real measurement data.

\section*{Acknowledgment}
This work was supported in part by the KU Leuven ``FlexIQ'' project (C2M/24/028) and is part of the strategic research project IMPROcap, funded by VLAIO and Flux50 under Grant HBC\_2022\_0733.

\end{document}